\PassOptionsToPackage{unicode}{hyperref}
\PassOptionsToPackage{hyphens}{url}
\PassOptionsToPackage{dvipsnames,svgnames,x11names}{xcolor}
\documentclass[
  11pt,
]{article}
\usepackage{amsmath,amssymb}
\usepackage{iftex}
\ifPDFTeX
  \usepackage[T1]{fontenc}
  \usepackage[utf8]{inputenc}
  \usepackage{textcomp} 
\else 
  \usepackage{unicode-math} 
  \defaultfontfeatures{Scale=MatchLowercase}
  \defaultfontfeatures[\rmfamily]{Ligatures=TeX,Scale=1}
\fi
\usepackage{lmodern}
\ifPDFTeX\else
\fi
\IfFileExists{upquote.sty}{\usepackage{upquote}}{}
\IfFileExists{microtype.sty}{
  \usepackage[]{microtype}
  \UseMicrotypeSet[protrusion]{basicmath} 
}{}
\makeatletter
\@ifundefined{KOMAClassName}{
  \IfFileExists{parskip.sty}{%
    \usepackage{parskip}
  }{
    \setlength{\parindent}{0pt}
    \setlength{\parskip}{6pt plus 2pt minus 1pt}}
}{
  \KOMAoptions{parskip=half}}
\makeatother
\usepackage{xcolor}
\usepackage[margin=1in]{geometry}
\usepackage{longtable,booktabs,array}
\usepackage{calc} 
\usepackage{etoolbox}
\makeatletter
\patchcmd\longtable{\par}{\if@noskipsec\mbox{}\fi\par}{}{}
\makeatother
\IfFileExists{footnotehyper.sty}{\usepackage{footnotehyper}}{\usepackage{footnote}}
\makesavenoteenv{longtable}
\providecommand{\tightlist}{%
  \setlength{\itemsep}{0pt}\setlength{\parskip}{0pt}}
\usepackage{lmodern}\usepackage{etoolbox}\usepackage{amssymb}
\AtBeginEnvironment{longtable}{\footnotesize}
\usepackage{url}
\usepackage{xcolor}
\renewcommand{\footnotesize}{\fontsize{8.5}{10}\selectfont}
\ifLuaTeX
  \usepackage{selnolig}  
\fi
\IfFileExists{bookmark.sty}{\usepackage{bookmark}}{\usepackage{hyperref}}
\IfFileExists{xurl.sty}{\usepackage{xurl}}{} 
\hypersetup{
  pdftitle={Managing Specifications, Not Code: A Feasibility Study of Graph \textbackslash rightarrow Contract \textbackslash rightarrow Code Development and Maintenance, Extending the Spec-as-Maintenance-Layer Idea of PROOF},
  pdfauthor={Henry Yeung},
  colorlinks=true,
  linkcolor={Maroon},
  filecolor={Maroon},
  citecolor={Blue},
  urlcolor={Blue},
  pdfcreator={LaTeX via pandoc}}

\title{Managing Specifications, Not Code: A Feasibility Study of Graph
\(\rightarrow\) Contract \(\rightarrow\) Code Development and
Maintenance, Extending the Spec-as-Maintenance-Layer Idea of PROOF}
\author{Henry Yeung\\\small BSc (Mathematics, minor in Computer Science)\\\small The Chinese University of Hong Kong\\\small \texttt{henry930@gmail.com}}
\date{}

\begin{document}
\maketitle
\begin{abstract}
Recent work (PROOF) shows that an LLM can maintain a codebase through a
specification graph recovered from the code. We extend that question in
two directions and test their feasibility: starting from specifications
and documents instead of recovering them from code, and covering
development as well as maintenance. Version control is built on source
diffs, but a line diff does not say which logic changed or what it
affects. We propose an agentic-AI coding method in which the unit of
management is the logic, not the code. A specification (here, a
board-game rulebook plus a small set of human rulings) is turned into a
typed knowledge graph; per-module contracts are generated from the graph
mechanically, locally and with zero model tokens; independent coder
agents write code from the contracts only; and the code is judged by the
same rule tests as the reference implementation. Program text is treated
as a projection of the graph, so a change request becomes a graph diff
and a contract diff rather than a line diff. A second, open test bed
(the combat rules of a CC-BY-licensed role-playing game reference
document, 299 tests) is added: the contract pipeline writes a
first-generation engine that passes 288/299 tests against 243/299 for a
conventional build, but the token advantage of contract-diff maintenance
over uploading source shrinks to about 3 times, without an accuracy
gain, on that smaller code base. A hyperbolic (Poincaré) layer over the
graph is proposed for later maintenance and debugging.

We test the method on the rules engine of a commercial board game
(referred to here as the Game) (374 rules, 572 graph nodes, 1,632 edges,
116 rule tests). With interface nodes in the graph, independent cloud
coders pass 113/116 rule tests (86/116 without them); an open-weight
model (DeepSeek V4 Flash), used as a stand-in for a local model, passes
94/116 in one shot and 103/116 after a no-test repair loop for under
US\$0.11. In a maintenance experiment with four rule changes, patching
the affected modules from the contract diff reproduced the reference
solution's pass/fail set in 4/4 cases using 7k--22k input tokens,
against about 126k for a conventional ``upload all source and describe
the change'' prompt (also 4/4), and it uploads no source code. A
conventional coder given the same rulebook and model passed 0/116 tests
without interface names and 87/116 with them, at similar
first-generation token cost. Regenerating whole modules from contracts
matched in only 2/4 cases and rewrote 800--2,100 lines per change, so it
is unsuitable for routine maintenance. Contract diffs are \emph{longer}
than source diffs, so our claim is that they are logically addressable,
not that they are smaller. We state plainly what is not yet shown for
this pipeline: fewer defects, easier debugging, lower CI/CD cost,
local-model feasibility, and any benefit of the hyperbolic layer.

\end{abstract}

\hypertarget{introduction}{%
\section{Introduction}\label{introduction}}

Software version management rests on the source diff. This works for
small changes, but for large software a diff of lines cannot say what a
change \emph{means}: which rule changed, which modules must follow, and
why a line moved. Reviewers reconstruct the logic from the code each
time. Structural differencing improves on text diff by working on syntax
trees,\footnote{J.-R. Falleri, F. Morandat, X. Blanc, M. Martinez, M.
  Monperrus. ``Fine-grained and Accurate Source Code Differencing.'' ASE
  2014, Västerås.
  \url{https://www.labri.fr/perso/falleri/img/slides/ase14.pdf} (slides;
  GumTree: \url{https://github.com/gumtreediff/gumtree})
  \label{fn:gumtree}} but it still describes how the program text
changed, not which piece of intended behaviour changed.

AI coding changes what is practical. If an agent can generate code from
a precise description, then the description, not the code, can be the
managed artifact. We therefore build, first, a typed graph of the
specification (rules, rulings, entities, states, actions, derived
quantities, interfaces and representation decisions); second, contracts
generated from the graph; and only third, code. Program text is a
\emph{projection} of the graph. Version management moves from code diff
to graph diff and contract diff, and each change can be recorded in
words as ``rule X changed, modules A and B are affected.''

\textbf{Thesis.} The object of software management should be the
specification and its graph, not the source code. Existing projects do
not keep such a specification, so recent work has to reconstruct one
from code (code \(\rightarrow\) spec \(\rightarrow\) code) before it can
manage anything.\footnote{X. Zhang, J. Lu, K. Liu, F. Xie. ``From
  Reading Code to Reading Spec: A Verified Layer for LLM-Driven Codebase
  Maintenance'' (PROOF). arXiv:2609.06383.
  \url{https://arxiv.org/pdf/2609.06383} \label{fn:proof}} That detour
is a workaround for an unmanaged specification, not a property of the
idea. We argue for, and test, the forward order: manage the graph and
contract, and treat code as a derived artifact that is generated,
verified by tests and, when needed, regenerated or patched.

We expect three practical benefits, and we separate what is shown here
from what is not.

\begin{enumerate}
\def\labelenumi{\arabic{enumi}.}
\tightlist
\item
  \textbf{More economical.} Contracts and graphs are built and checked
  locally with no model tokens, and only a contract diff, not source
  code, needs to reach a cloud model. \emph{Shown for maintenance token
  cost (Section 6); shown only for a stand-in local model for first
  generation.}
\item
  \textbf{Easier debugging.} A failing test maps to a rule node, then to
  a contract and a module, which narrows the search. \emph{Not yet
  measured.}
\item
  \textbf{Easier program updates.} A change is made at the level of
  logic and the code follows; the modules affected are computed locally
  from the graph diff. \emph{Shown at small scale (four changes, one
  engine).}
\end{enumerate}

We also propose a hyperbolic (Poincaré) embedding of the graph to
support maintenance and debugging, for example placing a new rule or
function by cold insertion and localising a bug to the nearest contract
node. We have not run these experiments in this paper, and earlier
retrieval experiments by the author found the advantage of hyperbolic
embeddings over plain graph and co-change retrieval to be small and not
statistically significant on 28 cases (Section 10).

\textbf{Scope.} This is a feasibility study that builds on and extends
the question raised by PROOF;\textsuperscript{\ref{fn:proof}} it does
not reuse PROOF's system, and our experiments use a different test bed
(a rulebook-derived game engine) and a different baseline. We ask: can
specifications, documents and graphs serve as the managed artifact for
development and maintenance, which tasks can they take over or improve,
and which remain open?

\textbf{Contributions.}

\begin{enumerate}
\def\labelenumi{\arabic{enumi}.}
\tightlist
\item
  A graph \(\rightarrow\) contract \(\rightarrow\) code pipeline with
  mechanical contract generation and a local graph checker (Section 3).
\item
  An evaluation on a 374-rule board-game engine: first generation by
  independent coders and by an open-weight stand-in for a local model
  (Section 5).
\item
  A maintenance-cost experiment comparing contract-diff patching,
  contract-only regeneration and a conventional source-upload prompt,
  scored against a reference solution (Section 6).
\item
  An honest measurement of source churn and diff size showing that the
  benefit of graph/contract diffs is addressability, not brevity
  (Section 9).
\item
  A map of which version-management tasks the graph/contract layer can
  take over, which need other layers, and which remain open (Section
  11).
\end{enumerate}

\hypertarget{related-work}{%
\section{Related Work}\label{related-work}}

\textbf{Source and structural differencing.} GumTree computes
fine-grained edit scripts on syntax trees and detects moved code,
improving on line-based diff.\textsuperscript{\ref{fn:gumtree}} These
tools describe \emph{how the text changed}. Our graph diff describes
\emph{which specified behaviour changed}; the two are complementary, and
we keep source diff for line-level merging.

\textbf{Design by contract.} Meyer's design by contract specifies each
routine by preconditions, postconditions and invariants.\footnote{B.
  Meyer. ``Applying `Design by Contract'.'' \emph{IEEE Computer} 25(10),
  1992.
  \url{https://www.kth.se/social/files/59526bfb56be5b4f17000807/meyer-92-contracts.pdf}
  \label{fn:dbc}} Our contracts are in this tradition but are generated
from a specification graph and are used to drive code generation by
independent agents, not only to document or check existing code.

\textbf{Code graphs for LLM agents.} Code property graphs merge syntax,
control flow and data flow for vulnerability discovery.\footnote{F.
  Yamaguchi, N. Golde, D. Arp, K. Rieck. ``Modeling and Discovering
  Vulnerabilities with Code Property Graphs.'' IEEE Symposium on
  Security and Privacy, 2014.
  \url{https://mlsec.tu-berlin.de/docs/2014-ieeesp.pdf} \label{fn:cpg}}
RepoGraph adds a repository-level line graph to software-engineering
agents and reports an average relative improvement of 32.8\% on
SWE-bench Lite.\footnote{S. Ouyang, W. Yu, K. Ma, Z. Xiao, Z. Zhang, M.
  Jia, J. Han, H. Zhang, D. Yu. ``RepoGraph: Enhancing AI Software
  Engineering with Repository-level Code Graph.'' arXiv:2410.14684.
  \url{https://arxiv.org/abs/2410.14684} \label{fn:repograph}}
CodexGraph stores a code graph in a graph database that the agent
queries, trading higher token use (about 102k vs 76k per task on
SWE-bench Lite in its comparison) for structure-aware
retrieval.\footnote{X. Liu, B. Lan, Z. Hu, Y. Liu, Z. Zhang, F. Wang, M.
  Shieh, W. Zhou. ``CodexGraph: Bridging Large Language Models and Code
  Repositories via Code Graph Databases.'' arXiv:2408.03910 (first
  submitted 7 Aug 2024; listed as work in progress).
  \url{https://arxiv.org/abs/2408.03910} \label{fn:codex}} These graphs
are \emph{extracted from existing code} to help an agent navigate it.
Ours is built \emph{from the specification before any code exists}.

\textbf{Specification-driven AI development.} Structured spec-driven
engineering feeds structured artifacts (Gherkin, domain models) to LLMs
and reports significantly higher test pass rates than
natural-language-only input in a pilot, with most failures traceable to
missing APIs and type mismatches.\footnote{S. Feng, B. Chen, B. H.
  Meyer, G. Mussbacher. ``LLM-Assisted Repository-Level Generation with
  Structured Spec-Driven Engineering.'' FSE Companion '26 (34th ACM
  Joint European Software Engineering Conference and Symposium on the
  Foundations of Software Engineering), Montreal, July 5--9, 2026. DOI
  10.1145/3803437.3805567. Preprint:
  \url{https://arxiv.org/pdf/2605.02455} \label{fn:ssde}} This agrees
with our finding that interface nodes matter. The Spec Growth Engine
proposes a machine-readable spec graph with a drift gate that blocks
merges when spec and code diverge, but reports no empirical
evaluation.\footnote{H. Grabowski (Hochschule Offenburg). ``The Spec
  Growth Engine: Spec-Anchored, Code-Coupled, Drift-Enforced
  Architecture for AI-Assisted Software Development.'' Preprint dated
  October 12, 2026. \url{https://arxiv.org/pdf/2606.27045}.
  \label{fn:sge}}

\textbf{Contracts and board-game generation.} CG² fine-tunes a model to
produce behavioural contracts (interface, preconditions, postconditions,
invariants) from a task and then generates code from them, reporting
pass@1 gains of 1.49 to 3.27 percentage points over direct generation on
1,007 TACO tasks.\footnote{B. T. Gidey, T. Yang, N. Akbarpour, S.
  Bartucci, F. Calimeri, S. Wang. ``Better Specifications, Better Code:
  Fine-Tuning LLMs for Behavioral Contract Generation'' (CG²).
  \url{https://arxiv.org/pdf/2610.25616} \label{fn:cg2}} This supports
contracts as an intermediate step, although on small programming tasks
rather than a managed system. Boardwalk tests whether LLMs can turn
natural-language board-game rules into working code, finding that the
best of three models produced error-free implementations for 55.6\% of
36 attempts, and reports no token or cost figures.\footnote{Á. G.
  Becker, G. B. de Oliveira, L. B. Rossato, A. R. Tavares. ``Boardwalk:
  Towards a Framework for Creating Board Games with LLMs.''
  arXiv:2508.16447. \url{https://arxiv.org/abs/2508.16447}
  \label{fn:boardwalk}} Our work uses a much larger rule set (374 rules)
and adds the maintenance setting.

\textbf{Documents, traceability and token claims.} R2Code links
requirements to the code that implements them and reports up to 41.7\%
lower token use than baselines on five datasets.\footnote{Y. Wang, J.
  Keung, X. Ma, Z. Mao, K. Chen, Y. Li. ``R2Code: A Self-Reflective LLM
  Framework for Requirements-to-Code Traceability.''
  \url{https://arxiv.org/pdf/2604.22432} \label{fn:r2code}} This is the
document-to-code link that an enterprise graph would need to keep
current. A recent measurement study argues that claims of
token-efficient code navigation are rarely measured and proposes
tokens-to-success at equal task success as the metric; its preliminary
results are conditional and often negative for one navigation
aid.\footnote{P. Xu. ``Does a Language Server Save Tokens for Coding
  Agents? A Measurement Methodology and Preliminary Study.'' June 2026.
  \url{https://arxiv.org/pdf/2608.13568} \label{fn:xu}} We follow its
caution in reporting that first-generation cost is not clearly lower. A
position paper argues that routine software should be ported to a
canonical, governed specification form, but states that its large cost
ranges are hypotheses and not measured results.\footnote{J. Taylor
  (NeverHuman Research). ``No Accidental Software: Agent-First Canonical
  Code for Human-Code Entropy Reduction and 30\(\times\)--500\(\times\)
  Lower Frontier-Model Requirements.''
  \url{https://arxiv.org/pdf/2606.14357} \label{fn:taylor}}

\textbf{Closest work.} PROOF maintains a codebase through a hierarchical
natural-language specification graph that mirrors the call graph; it
abstracts existing code into the spec, verifies the spec by
reconstructing code from it, and then uses the spec to localise and
apply changes, reporting 100\% test pass at Pass@3 on Flask and Seaborn
and 96.8\% on Pytest.\textsuperscript{\ref{fn:proof}} We read this as
independent support for our thesis: when the specification is the
working artifact, maintenance by LLM becomes workable. It also shows the
cost of not having managed the specification from the start, since PROOF
must first recover one from code, and the recovered spec is only trusted
after it reconstructs code that passes the original tests. We go the
other way: specification \(\rightarrow\) graph \(\rightarrow\) contract
\(\rightarrow\) code on a rulebook with no prior code. We also report a
maintenance token-cost comparison with a conventional baseline, that
regeneration is unstable, and that contract diffs are not shorter. We do
not compare numbers with PROOF: it reconstructs existing code from a
spec recovered from that code, on its own test suites, so its scores are
not on the same scale as ours. The comparison we run is the practical
one, against ordinary AI-assisted development without a graph or
contract, given the same model, the same rules and the same tests
(Sections 5, 6, 7 and 8).

\textbf{Hyperbolic embeddings.} Poincaré embeddings represent
hierarchies in low dimension,\footnote{M. Nickel, D. Kiela. ``Poincaré
  Embeddings for Learning Hierarchical Representations.'' NeurIPS 2017
  (arXiv:1705.08039). \url{https://arxiv.org/abs/1705.08039}
  \label{fn:poincare}} and hyperbolic knowledge-graph embeddings (AttH)
do so for relational graphs.\footnote{I. Chami, A. Wolf, D.-C. Juan, F.
  Sala, S. Ravi, C. Ré. ``Low-Dimensional Hyperbolic Knowledge Graph
  Embeddings.'' ACL 2020, pp.~6901--6914.
  \url{https://aclanthology.org/2020.acl-main.617} \label{fn:attH}} We
use this as the motivation for a maintenance layer, not as a result.

\textbf{SWE-bench.} SWE-bench evaluates models on resolving real GitHub
issues.\footnote{C. E. Jimenez, J. Yang, A. Wettig, S. Yao, K. Pei, O.
  Press, K. Narasimhan. ``SWE-bench: Can Language Models Resolve
  Real-World GitHub Issues?'' ICLR 2024.
  \url{https://arxiv.org/abs/2310.06770} \label{fn:swebench}} Our
setting differs: the test bed is generated from a rulebook, not drawn
from existing issues.

\hypertarget{method}{%
\section{Method}\label{method}}

\textbf{Pipeline.}

\begin{verbatim}
rulebook + human rulings
      |  (LLM + human review)
      v
typed knowledge graph --> local checker (0 tokens)
      |  (deterministic script)
      v
per-module contracts (COMMON, BINDING, one per module)
      |  (independent coder agents, one per module)
      v
code --> rule tests (same suite as the reference engine)
\end{verbatim}

\textbf{Graph.} Nodes are typed: rule, ruling, entity, state, action,
derived, component and constant, plus (in v2) api, repr and decision.
Edges include constrains, reads, writes, calls, triggers, order,
member\_of, implements, binds and resolves. The v2 graph for the Game's
stock round has 572 nodes and 1,632 edges. Human rulings (R1--R17)
resolve ambiguities in the rulebook; for example, buying and selling
shares both count as a sale (R16).

\textbf{Contracts.} A script generates ten contract files from the
graph: COMMON, BINDING and one per module (shares, certificates,
company\_formation, bidding, turn\_order, trains, scoring,
round\_manager). Each module contract lists the exported names, their
aliases, signatures, preconditions, effects and the rules they
implement. Generation is deterministic and costs no tokens.

\textbf{Coders.} Eight coder agents each write one module from COMMON,
BINDING and their own contract plus the unchanged given code. Calls
between modules go only through the APIs in BINDING.

\textbf{Checker.} A local script validates the graph (for instance, that
every cited rule exists). It runs at zero token cost but cannot detect
naming or return-type convention gaps, which we found only through
tests.

\textbf{Verification.} The generated engine is judged by the same rule
tests that the reference engine passes. Regeneration is
nondeterministic, so tests are required.

\textbf{Hyperbolic layer (proposed).} Embed graph nodes, including
contract and code nodes, in a Poincaré ball. For maintenance, a new rule
or function is placed by cold insertion and compared against its true
neighbours; for debugging, a failing test is mapped to the nearest
contract node. This layer is \textbf{not evaluated in this paper}.

\hypertarget{experimental-setup}{%
\section{Experimental Setup}\label{experimental-setup}}

\textbf{Test bed.} An online implementation of the Game, a published
multiplayer board game with a long, dense rulebook; all experiment code
lives in a separate \texttt{verification/} directory of the repository,
apart from the original source. The reference is the original engine;
there are 116 rule tests derived from 374 extracted rules. Several
test-facing name aliases (such as \texttt{certificate\_limit} for
\texttt{cert\_limit}) are not in the first graph version.

\textbf{Models.} ``Cloud coders'' are Claude-family agents. As a
stand-in for a \emph{local} model we use DeepSeek V4 Flash via
OpenRouter, a hosted open-weight model; this is a simulation, and
running a model on the author's own machine is future work.

\textbf{Maintenance experiment.} Four changes: M1, loan interest 50\%
\(\rightarrow\) 25\% (rounded up); M2, bank-pool cap 5 \(\rightarrow\) 6
share units; M3, in phase 3 and later a minor company's starting
treasury is half the winning bid (rounded down); S1, a new mechanic: a
5\% brokerage fee (rounded up) on every share purchase and every winning
bid, paid to the bank, with a new function
\texttt{shares.brokerage\_fee}. For each change we wrote a reference
patch and recorded its exact set of passing and failing tests as the
\emph{oracle}; an arm succeeds only if its pass/fail set equals the
oracle's (121 tests including new acceptance tests). Affected modules
are computed locally from the graph diff.

\textbf{Arms.} \emph{B}: regenerate each affected module from the new
contract only. \emph{C}: give the model the contract diff and the
module's current code and ask for an updated file. \emph{D}:
conventional baseline --- a change description plus the full source of
all eight modules (about 126k input tokens), asking for the updated
files. Model: DeepSeek V4 Flash, temperature 0, one run per cell.

\textbf{Metrics.} Input and output tokens, cost, modules touched,
agreement with the oracle, and lines of source changed.

\hypertarget{results-i-first-generation}{%
\section{Results I: First Generation}\label{results-i-first-generation}}

\begin{longtable}[]{@{}
  >{\raggedright\arraybackslash}p{(\columnwidth - 2\tabcolsep) * \real{0.5000}}
  >{\raggedright\arraybackslash}p{(\columnwidth - 2\tabcolsep) * \real{0.5000}}@{}}
\toprule\noalign{}
\begin{minipage}[b]{\linewidth}\raggedright
Setting
\end{minipage} & \begin{minipage}[b]{\linewidth}\raggedright
Result
\end{minipage} \\
\midrule\noalign{}
\endhead
\bottomrule\noalign{}
\endlastfoot
Coders from contracts, before interface nodes & 86/116 rule tests \\
After adding api / repr / decision nodes to the graph & 113/116 \\
DeepSeek V4 Flash, one-shot & 94/116 \\
DeepSeek V4 Flash after a no-test repair loop & 103/116, total cost
\textless{} US\$0.11 \\
\end{longtable}

\textbf{Conventional first-generation baseline.} To place these numbers
against ordinary AI-assisted development, we ran the same model on the
same 8 modules, given code and 116 tests, but without graph or contract:
the coder receives the full rulebook text (about 59k prompt tokens per
call including the given code), the rulings, the given code and a
one-line description of each module. \emph{Baseline A} gets nothing
else; \emph{baseline B} is also given the interface list (names,
signatures, aliases) taken from our graph's API nodes, so B benefits
from our graph. After generation we applied the same repair loop as for
our run (smoke-scenario traceback only, no tests), up to five rounds.

\begin{longtable}[]{@{}
  >{\raggedright\arraybackslash}p{(\columnwidth - 8\tabcolsep) * \real{0.2000}}
  >{\raggedright\arraybackslash}p{(\columnwidth - 8\tabcolsep) * \real{0.2000}}
  >{\raggedright\arraybackslash}p{(\columnwidth - 8\tabcolsep) * \real{0.2000}}
  >{\raggedright\arraybackslash}p{(\columnwidth - 8\tabcolsep) * \real{0.2000}}
  >{\raggedright\arraybackslash}p{(\columnwidth - 8\tabcolsep) * \real{0.2000}}@{}}
\toprule\noalign{}
\begin{minipage}[b]{\linewidth}\raggedright
\end{minipage} & \begin{minipage}[b]{\linewidth}\raggedright
Generation tokens in / out
\end{minipage} & \begin{minipage}[b]{\linewidth}\raggedright
Gen.~cost
\end{minipage} & \begin{minipage}[b]{\linewidth}\raggedright
Repair
\end{minipage} & \begin{minipage}[b]{\linewidth}\raggedright
Rule tests
\end{minipage} \\
\midrule\noalign{}
\endhead
\bottomrule\noalign{}
\endlastfoot
Conventional A (rulebook only) & 471,942 / 85,465 & \$0.074 & 2 calls,
\$0.012 & 0/116 (the tests cannot import the coder's module names) \\
Conventional B (+ interface list) & 492,838 / 50,316 & \$0.043 & 5
calls, \$0.015 & 0/116 strict; 87/116 with the same alias lines we gave
our run \\
Graph-first, DeepSeek (ours) & 394,260 / 48,456 & \(\approx\)\$0.077 & 3
calls, \(\approx\)\$0.025 & 94/116 raw; 103/116 after repair \\
\end{longtable}

Four observations. (1) Cross-module coupling failures disappear once the
graph states them as interface nodes, in agreement with the finding that
missing APIs and type mismatches dominate failures in spec-driven
generation.\textsuperscript{\ref{fn:ssde}} (2) \textbf{Without interface
names a conventional coder cannot satisfy the tests at all} (A: 0/116),
and with an interface list (which our graph provides) it reaches 87/116
after repair, against 103/116 for graph-first. (3)
\textbf{First-generation cost is similar, not clearly lower.} Generation
used about 16--20\% fewer input tokens than the conventional runs and
similar dollars; the difference in quality, not in cost, is what we
observe. This excludes the tokens spent to build the graph itself
(290,590 agent tokens, Section 7), so the comparison favours our method
on cost; paying back that cost through maintenance is the argument of
Sections 6 and 7. (4) Parallel generation is a choice within our method:
five parallel agents took about 126 s and 478k tokens against about 203
s and 142k tokens for one agent writing the stock-round modules in turn,
with the same rule-test results. A single call per module with low
reasoning effort worked; at medium effort the model spent about 60k
completion tokens with empty output on two modules, so cost control
needs care. All cells are single runs.

\hypertarget{results-ii-maintenance-cost}{%
\section{Results II: Maintenance
Cost}\label{results-ii-maintenance-cost}}

Input tokens, and whether the arm's pass/fail set equals the oracle's
(\(\checkmark\) / \(\times\)). Affected modules: M1 6, M2 4, M3 2, S1 2.

\begin{longtable}[]{@{}
  >{\raggedright\arraybackslash}p{(\columnwidth - 8\tabcolsep) * \real{0.2000}}
  >{\raggedright\arraybackslash}p{(\columnwidth - 8\tabcolsep) * \real{0.2000}}
  >{\raggedright\arraybackslash}p{(\columnwidth - 8\tabcolsep) * \real{0.2000}}
  >{\raggedright\arraybackslash}p{(\columnwidth - 8\tabcolsep) * \real{0.2000}}
  >{\raggedright\arraybackslash}p{(\columnwidth - 8\tabcolsep) * \real{0.2000}}@{}}
\toprule\noalign{}
\begin{minipage}[b]{\linewidth}\raggedright
Change
\end{minipage} & \begin{minipage}[b]{\linewidth}\raggedright
C: contract-diff patch
\end{minipage} & \begin{minipage}[b]{\linewidth}\raggedright
D: conventional
\end{minipage} & \begin{minipage}[b]{\linewidth}\raggedright
B: regenerate (before aliases)
\end{minipage} & \begin{minipage}[b]{\linewidth}\raggedright
B (after aliases)
\end{minipage} \\
\midrule\noalign{}
\endhead
\bottomrule\noalign{}
\endlastfoot
M1 interest & 21,749 \(\checkmark\) & 126,238 \(\checkmark\) & 293,979
\(\times\) & \(\times\) (107/115) \\
M2 pool cap & 14,781 \(\checkmark\) & 126,190 \(\checkmark\) & 188,517
\(\times\) & \(\times\) (112/114) \\
M3 minor treasury & 7,384 \(\checkmark\) & 126,278 \(\checkmark\) &
103,780 \(\times\) & \(\checkmark\) \\
S1 brokerage fee & 7,995 \(\checkmark\) & 126,478 \(\checkmark\) & --- &
\(\checkmark\) (108,103) \\
\end{longtable}

Costs per cell were between US\$0.0005 and US\$0.03, so dollar cost
differs little at this scale; the difference is in input tokens, in what
is uploaded, and in which modules are touched.

Findings.

\begin{itemize}
\tightlist
\item
  \textbf{Patching works.} Contract-diff patching matched the oracle 4/4
  with 6--17\(\times\) fewer input tokens than the conventional prompt,
  and no source code beyond the affected modules left the machine. The
  conventional baseline also matched 4/4, so this is a saving in tokens
  and exposure, not a gain in correctness.
\item
  \textbf{Regeneration is unstable.} With the first graph, regenerating
  affected modules failed in 3/3 cases because test-facing names
  (e.g.~\texttt{\_face\_value}) were missing from the graph. After
  adding five alias attributes to the graph, regeneration matched in
  2/4, with 107/115 and 112/114 in the others. Regeneration is therefore
  suitable for re-synchronisation after structural change, with the
  tests and a repair loop, and not for routine edits.
\item
  \textbf{The baseline is weak.} Arm D uploads every module. A tool that
  retrieves only relevant files would send far fewer tokens, and our
  6--17\(\times\) figure would shrink. Section 7 reports a
  keyword-retrieval baseline (arm E) for exactly this reason.
\end{itemize}

\hypertarget{cost-of-building-the-graph-and-break-even}{%
\section{Cost of Building the Graph, and
Break-Even}\label{cost-of-building-the-graph-and-break-even}}

First generation and maintenance have to be read together, because the
graph is built once and reused. We therefore counted what the graph
cost. The graph was built by cloud agents; the token counts below are
the agent tool's own totals, which include re-read context and are
\emph{not} comparable with the API token counts in the DeepSeek
experiments. Building the v1 graph from the rulebook took 210,473 tokens
and extending it with the interface layer (API, representation and
decision nodes) took 80,117, so 290,590 in total; writing the contract
generator took a further 120,972 (411,562 as an upper bound). After
that, contract generation is a local script. Rulings by the author and
our own coordination are not counted.

We also ran a stronger conventional maintenance baseline, \emph{arm E}:
a keyword search picks the two modules most similar to the change
request, and the model receives only those. Arm E used 45k--54k tokens
per change (input plus output; mean 49,034) against 147,019 for the
upload-everything baseline D and 27,301 for contract-diff patching C. It
matched the oracle in 2 of 4 changes: for M1 it chose the wrong second
module and broke an import, and for M2 it missed the module that holds
the pool cap.

\begin{longtable}[]{@{}lll@{}}
\toprule\noalign{}
Per change (input + output tokens) & Mean & Matches oracle \\
\midrule\noalign{}
\endhead
\bottomrule\noalign{}
\endlastfoot
D: upload all source & 147,019 & 4/4 \\
E: retrieve two modules by keyword & 49,034 & 2/4 \\
C: contract-diff patch & 27,301 & 4/4 \\
\end{longtable}

Dividing the graph cost by the mean saving per change gives a break-even
point. Against D, the saving is about 119,700 tokens per change, so the
graph pays for itself after about 2.4 to 3.4 changes. Against E, the
saving is about 21,700 tokens per change, so it takes about 13 to 19
changes, and E's failed runs would add rework not counted here. These
figures mix two token accountings, come from single runs of four changes
on one small engine, and ignore human time. They show the shape of the
argument: graph construction is a fixed cost that pays back through
maintenance, and the more capable the conventional baseline, the more
changes it takes. Graph cost grows with the size of the specification,
and baseline cost grows with the size of the code, so the break-even for
a large system may differ in either direction.

\textbf{The graph as an investment, not only a cost.} The break-even
above treats graph construction as a cost to be recovered by token
savings. We think that undersells it. Most software is not built once
and left alone, and even a production house builds the same modules, or
templates, for many projects. A graph and its contracts are a reusable,
reviewable asset: they make each decision accountable to a named rule
and owner, give each change a record in terms of logic, and can be
carried to the next project or variant. In this view the construction
tokens buy management quality, and the token saving per change is one
measurable part of the return. We have measured only that part.
Accountability and efficiency of management are argued here, not tested,
and reuse across projects is untested: a natural test is the rulebook's
own scenario variants, where a second game setup would be produced from
the existing graph by a graph diff and compared against building it
conventionally. For a genuinely one-off project that is never
maintained, the graph remains a pure cost.

\hypertarget{second-test-bed-open-rules-dd-5e-srd-5.1}{%
\section{Second Test Bed: Open Rules (D\&D 5e SRD
5.1)}\label{second-test-bed-open-rules-dd-5e-srd-5.1}}

To reduce dependence on one commercial rulebook, and so that the whole
test bed can be published, we repeated the pipeline on the System
Reference Document 5.1 of a widely played tabletop role-playing game,
released under CC-BY-4.0. The scope is its core combat rules (ability
checks, saving throws, advantage and disadvantage, conditions,
initiative and turns, movement, attacks, grapple and shove, cover,
damage, death, rests; about 23,000 words); spellcasting is left to
future work. The graph has 336 nodes (143 rules, 41 actions, 35 derived
values, 47 states, 24 rulings for places where the text is ambiguous or
silent) and 872 edges; the local checker reports no violation. Five
independent coders (DeepSeek V4 Flash, temperature 0) each wrote one
module from mechanically generated contracts; 299 test cases from about
150 test functions, written by the author from the same text, judge the
result.

\textbf{First generation.} The contract needed three versions. Version 1
did not qualify cross-module calls with a module name (import errors; no
test could run). Version 2 did not say which names the given data model
exports, so coders imported non-existent constants. With version 3 the
engine loaded without repair and passed 288/299 tests (of the 11
failures, 8 are coder errors and 3 are gaps in the contract: a
situation-flag name, where a Help record is stored, and how ``seen
clearly'' is decided). The conventional baseline received the same
interface, error codes and rulings, but the raw rules text instead of
the contracts: 96/299 at first (import error) and 243/299 after one
repair. The contract versions were tuned on this test bed, so the
comparison favours the contracts.

\textbf{Maintenance.} Five changes (resistance rounds up; cover bonuses
+3/+6; temporary hit points stack; poisoned also disadvantages saving
throws; a new flanking rule with a new function), four arms as in
Section 4, three runs each (60 runs). Oracle: the base pass set, minus
tests the change invalidates, plus new tests.

\begin{longtable}[]{@{}lll@{}}
\toprule\noalign{}
Arm & Matches oracle & Mean input / output tokens \\
\midrule\noalign{}
\endhead
\bottomrule\noalign{}
\endlastfoot
B regenerate from contract & 1/15 & 18,440 / 17,174 \\
C contract diff + current code & 14/15 & 6,437 / 7,775 \\
D conventional: all source & 15/15 & 19,538 / 5,614 \\
E keyword retrieval, two modules & 15/15 & 8,518 / 5,206 \\
\end{longtable}

C uses about one third of D's input tokens, but no accuracy advantage
appears, and the cost per change is about the same, because this engine
is small (about 2,000 lines, 19.5k tokens) and retrieval finds the right
files whenever the request names the concepts. Regeneration (B) fails as
in Section 6. The advantage of contract diffs over uploading source is
therefore much smaller here than for the Game (6 to 17 times fewer input
tokens), and it depends on code size.

\textbf{Attribution.} This work uses material from the System Reference
Document 5.1 by Wizards of the Coast LLC, available at
https://dnd.wizards.com/resources/systems-reference-document, licensed
under CC-BY-4.0 (https://creativecommons.org/licenses/by/4.0/legalcode).
Rule texts in the graph are our paraphrases and selections; changes were
made (restructuring into a graph, summarising, and house-rule variants
used only as test changes). The work is not endorsed by or affiliated
with Wizards of the Coast. Only SRD content is used.

\hypertarget{results-iii-source-churn-and-diff-size}{%
\section{Results III: Source Churn and Diff
Size}\label{results-iii-source-churn-and-diff-size}}

Lines changed (added + removed) in the engine source, and the size of
the graph and contract diffs:

\begin{longtable}[]{@{}
  >{\raggedright\arraybackslash}p{(\columnwidth - 12\tabcolsep) * \real{0.1429}}
  >{\raggedright\arraybackslash}p{(\columnwidth - 12\tabcolsep) * \real{0.1429}}
  >{\raggedright\arraybackslash}p{(\columnwidth - 12\tabcolsep) * \real{0.1429}}
  >{\raggedright\arraybackslash}p{(\columnwidth - 12\tabcolsep) * \real{0.1429}}
  >{\raggedright\arraybackslash}p{(\columnwidth - 12\tabcolsep) * \real{0.1429}}
  >{\raggedright\arraybackslash}p{(\columnwidth - 12\tabcolsep) * \real{0.1429}}
  >{\raggedright\arraybackslash}p{(\columnwidth - 12\tabcolsep) * \real{0.1429}}@{}}
\toprule\noalign{}
\begin{minipage}[b]{\linewidth}\raggedright
Change
\end{minipage} & \begin{minipage}[b]{\linewidth}\raggedright
Graph diff (nodes)
\end{minipage} & \begin{minipage}[b]{\linewidth}\raggedright
Contract diff (lines, files)
\end{minipage} & \begin{minipage}[b]{\linewidth}\raggedright
Reference patch
\end{minipage} & \begin{minipage}[b]{\linewidth}\raggedright
C: patch
\end{minipage} & \begin{minipage}[b]{\linewidth}\raggedright
D: conventional
\end{minipage} & \begin{minipage}[b]{\linewidth}\raggedright
B: regenerate
\end{minipage} \\
\midrule\noalign{}
\endhead
\bottomrule\noalign{}
\endlastfoot
M1 & 8 & 72 (7) & 2 & 18 & 9 & 2,123 \\
M2 & 7 & 54 (4) & 4 & 6 & 6 & 1,196 \\
M3 & 4 & 22 (2) & 2 & 19 & 5 & 804 \\
S1 & 6 & 51 (4) & 20 & 23 & 27 & 945 \\
\end{longtable}

\begin{itemize}
\tightlist
\item
  Patching and the conventional prompt change a handful to a few dozen
  source lines. Regeneration rewrites 800--2,100 lines per change, which
  a source-based review process cannot absorb. This is why whole-module
  regeneration cannot be a routine maintenance method.
\item
  Contract diffs are \emph{longer} than source diffs (for example 72
  lines against 2 for M1) because one rule touches several module
  contracts and BINDING. \textbf{We therefore do not claim that graph or
  contract diffs are smaller.} The claim is that they are indexed by
  rule and module, so a reviewer can see which rule changed and which
  modules follow without reading code. Whether that makes review easier
  remains to be tested with human or model reviewers.
\end{itemize}

\hypertarget{the-hyperbolic-layer-current-evidence-and-plan}{%
\section{The Hyperbolic Layer: Current Evidence and
Plan}\label{the-hyperbolic-layer-current-evidence-and-plan}}

This paper does not evaluate the hyperbolic layer. For context, earlier
retrieval experiments by the author on leak-type bugs (target methods
missed by a change) used 28 evaluable cases from 13 Java repositories.
All retrievers were about ten times better than random, but no embedding
method was significantly better than plain graph retrieval plus
co-change history; for example, hit@10 was 0.286 for a joint Poincaré
space against 0.250 for graph-only and 0.357 for graph plus co-change,
and all paired-bootstrap intervals except one (a hierarchy-only Lorentz
space doing \emph{worse}) included zero. Embeddings were not tuned per
case and used one seed. Paper 2 reached the same conclusion on commit
selection: commit-risk AUC was 0.856 without and 0.849 with Poincaré
features, Euclidean controls were indistinguishable, and Poincaré
distance did not beat the plain graph slice in AI review.\footnote{H.
  Yeung. ``KG-AST for Cheaper CI/CD: Budgeted Test Selection and AI Bug
  Review.'' arXiv:2611.06950 (dated 2026-10-15).
  \url{https://arxiv.org/abs/2611.06950} \label{fn:p2}} So the advantage
of hyperbolic space is \emph{not established} by that evidence.

Planned experiments, which the method motivates and which will decide
whether the layer earns its place:

\begin{enumerate}
\def\labelenumi{\arabic{enumi}.}
\tightlist
\item
  \textbf{Cold insertion.} Place a new rule or function into the
  embedding of the graph without retraining; compare its position with
  its true graph neighbours, against a Euclidean control.
\item
  \textbf{Bug localisation.} Inject rule errors into generated code;
  compare ``failing test \(\rightarrow\) rule node \(\rightarrow\)
  module'' against searching the whole source, on tokens and hit rate.
\item
  \textbf{Search-range reduction for maintenance.} Test whether
  embedding neighbourhoods predict which modules a change affects,
  against the graph-diff computation already used in Section 6.
\end{enumerate}

\hypertarget{what-the-graphcontract-layer-can-take-over-and-what-it-cannot}{%
\section{What the Graph/Contract Layer Can Take Over, and What It
Cannot}\label{what-the-graphcontract-layer-can-take-over-and-what-it-cannot}}

\begin{longtable}[]{@{}
  >{\raggedright\arraybackslash}p{(\columnwidth - 4\tabcolsep) * \real{0.3333}}
  >{\raggedright\arraybackslash}p{(\columnwidth - 4\tabcolsep) * \real{0.3333}}
  >{\raggedright\arraybackslash}p{(\columnwidth - 4\tabcolsep) * \real{0.3333}}@{}}
\toprule\noalign{}
\begin{minipage}[b]{\linewidth}\raggedright
Version-management task
\end{minipage} & \begin{minipage}[b]{\linewidth}\raggedright
Evidence here
\end{minipage} & \begin{minipage}[b]{\linewidth}\raggedright
Status
\end{minipage} \\
\midrule\noalign{}
\endhead
\bottomrule\noalign{}
\endlastfoot
Recording \emph{what logic changed} in words & Graph diff is
rule/module-indexed; readability not yet evaluated & Can improve (needs
review study) \\
Impact analysis (which modules must change) & Computed locally from the
graph diff at zero tokens; drove correct patches in 4/4 cases & Can take
over \\
Maintenance token cost and privacy & 6--17\(\times\) fewer input tokens;
no source upload (n=1, weak baseline) & Can improve (needs stronger
baseline) \\
Checking and regression of logic errors & Rule tests map to rule nodes;
local checker & Can take over, in part \\
Debugging localisation & Path from test to rule to module is available;
not measured & Open \\
Line-level merge and conflict resolution & Graph diff does not address
it & Source diff remains \\
Syntax, types, formatting & Linters and compilers suffice & Graph not
needed \\
UI appearance, concurrency, performance, external integration &
Contracts cover only part; need other test layers & Open \\
Errors in the specification itself & Needed human rulings (e.g.~R6b is
provisional) & Human \\
Correctness of the graph itself & Built by an LLM; naming/return-type
conventions had gaps & Needs improvement \\
\end{longtable}

The method suits \textbf{logic-dense, rule-explicit} applications such
as game engines, billing, compliance and state machines. The two layers
coexist: the graph and contract own the logic; source diff remains for
line-level merging and implementation detail. We do not argue that the
graph replaces source control.

\hypertarget{discussion-where-specifications-come-from-and-who-can-work-with-them}{%
\section{Discussion: Where Specifications Come From, and Who Can Work
With
Them}\label{discussion-where-specifications-come-from-and-who-can-work-with-them}}

\emph{This section states hypotheses and scope. None of it is tested by
the experiments above.}

\textbf{Sources of the graph.} Companies usually already hold
requirements, design notes, API descriptions and library documentation,
but these are rarely structured so that an AI coding agent can use them
systematically. Our rulebook case is the same shape of problem: a
document corpus is turned into a typed graph and contracts, with human
rulings where the text is ambiguous or silent (we needed more than ten).
For existing software the practical route is mixed: build the graph from
documents; check the code against the graph to expose drift; and
reverse-engineer from code, followed by questions to the people who own
the software, only where documents are missing.

\textbf{What reverse engineering cannot recover.} Code shows what the
software does, not why. It may encode bugs as behaviour, depend on
external systems, data and configuration that the code does not contain,
and has parts (appearance, performance, concurrency) that contracts
describe only partly. Reverse-engineered specifications therefore need
human confirmation and a test suite to check them, a limitation PROOF
also states.\textsuperscript{\ref{fn:proof}}

\textbf{Why enterprises might want this.} A managed specification is
readable by people who do not read code. We hypothesise that this (a)
fits company requirements for traceability and approval, because each
change is a recorded change to named rules; (b) lets other departments,
such as product, operations, legal and support, take part by correcting
or extending the specification; and (c) lets them see the state of the
work and of the tests per rule. In our game case the rulings were
exactly this: a non-programmer can decide whether a rule is right. We
have not tested any of (a)--(c) with real users, and a spec that others
can edit also needs access control and review, which we have not
studied.

\textbf{A small reverse-direction pilot.} To see how the contract layer
behaves when contracts are recovered from code, as PROOF does, we built
one-sentence-per-behaviour contracts for 22 modules of Flask 2.2.2 and
applied five real change requests (each arm three runs, same model).
Contract-diff patching used about 31\% of the tokens of uploading all
source and matched it in accuracy overall, but offered no advantage over
two-file keyword retrieval on requests that name the relevant code, and
where a reverse-built contract was wrong the wrong patch followed. This
is a pilot only (five requests, one model), and the main experiments
here go in the forward direction.

\textbf{Risks.} Documents drift from code; different teams use different
formats; sensitive material means graph building should run locally,
which we have not shown with a local model; and a wrong specification is
faithfully implemented.

\hypertarget{limitations}{%
\section{Limitations}\label{limitations}}

\begin{itemize}
\tightlist
\item
  Single run per cell; four changes; one small engine. No variance
  estimates.
\item
  The graph was built by an LLM with human rulings; one ruling (R6b: a
  winning bid counts as a sale) is provisional, and eleven decisions are
  still awaiting the author's ruling.
\item
  The Game is public, so training-data contamination cannot be excluded.
\item
  The second test bed (Section 8) has one author for graph and tests;
  the contracts were tuned over three versions on its failures; tests
  come from the same text as the graph; three runs per cell;
  spellcasting is not covered; the rule set is widely implemented, so
  contamination is likely.
\item
  The retrieval baseline is a simple keyword search; an agentic tool
  with a stronger model may do better. Graph-building and maintenance
  token counts use different accountings (agent tool totals versus API
  tokens).
\item
  The ``local model'' is a hosted open-weight model; real local
  generation of both source and graph, which is the key premise of the
  privacy argument, has not been tested.
\item
  Related benefits are supported by Paper 2 only for graphs
  \emph{extracted from existing code}, and not for this pipeline. Paper
  2 scores commit risk to direct heavy tests and AI review: on 20 Java
  projects, heavy testing on only the riskiest 20\% of commits (the
  other 80\% skip it) covered 64.6\% of bug-introducing commits, against
  49.5\% for a biggest-change heuristic and 19.6\% for random selection,
  and AI review found a later-fixed bug exactly in 26\% of 98 cases from
  the diff alone and 32\% with graph
  context.\textsuperscript{\ref{fn:p2}} This is a clear reduction in
  CI/CD test scope, which is a cost saving by proxy; it does not report
  CI minutes or money. We have no experiment here on defect rate,
  debugging effort, CI/CD cost or review effort, and easier review is
  not tested in any of our work.
\item
  Regeneration is nondeterministic and tests are needed to catch its
  drift.
\item
  The unit tests are derived from the same rulebook that produces the
  graph, which limits independence.
\end{itemize}

\hypertarget{conclusion}{%
\section{Conclusion}\label{conclusion}}

\textbf{What we found.} For rule-dense software, managing the
specification graph and its contracts instead of the source is workable.
Contracts generated mechanically from a typed graph removed cross-module
coupling failures and let independent coders reach 113/116 rule tests (a
cloud model) and, for an open-weight stand-in for a local model, 94/116
in one shot and 103/116 after repair; a conventional coder given the
same rulebook reached 0/116 without interface names and 87/116 with
them. For maintenance, patching from the contract diff matched a
reference solution in all four changes with 6--17 times fewer input
tokens than uploading the source and without uploading any source.
Whole-module regeneration was unstable and too large to review. Contract
diffs are not shorter than code diffs; their value is that they are
addressable by rule and module. First-generation cost was similar to a
conventional baseline and building the graph is an extra fixed cost, so
the saving is in maintenance: it pays back after about 3 changes against
an upload-everything baseline and about 13 to 19 against a
keyword-retrieval baseline, on our small engine.

\textbf{Implications for software engineering practice.} The setting
where this matters most is corporate software that lives for years:
maintenance usually dominates cost, knowledge sits in people and
scattered documents, and source code is confidential.

\begin{itemize}
\tightlist
\item
  \emph{Corporate maintenance.} A change request becomes a graph and
  contract diff that names the rules and modules it affects, computed
  locally. Only the contract diff, not the source, is sent to a model,
  which limits both token cost and exposure of proprietary code. The
  reviewer reads which rule changed rather than reconstructing intent
  from a line diff.
\item
  \emph{In-house development.} Companies already hold requirements,
  design notes and API descriptions; structuring them as a graph makes
  them usable by an AI coding agent and by colleagues who do not read
  code. Rulings, as in our game case, become explicit recorded decisions
  by named owners, and the graph keeps the logic when staff or code
  change.
\item
  \emph{Governance.} Version management at the level of the
  specification gives traceability from a requirement to the module and
  test that implement it, which suits audit and approval processes. We
  have not tested review effort, cross-department use or access control,
  and these remain hypotheses.
\end{itemize}

\textbf{Limits.} The method suits logic-dense software; appearance,
concurrency, performance and external integration need other layers, and
source diff remains for line-level merging. The evidence is one small
engine, one model family and single runs. Easier debugging, lower CI/CD
cost for this pipeline, local-model feasibility and the hyperbolic layer
remain to be shown; Section 15 lists how.

\hypertarget{future-work}{%
\section{Future Work}\label{future-work}}

\begin{enumerate}
\def\labelenumi{\arabic{enumi}.}
\tightlist
\item
  A conventional baseline run with an agentic tool and with a stronger
  model, a measured (API) count of graph-building tokens, repetitions
  with statistics, at least one large structural change, and the
  \emph{cost of building the graph} counted against the saving. We would
  report tokens-to-success at equal task success, following the
  measurement methodology proposed for coding-agent token
  claims.\textsuperscript{\ref{fn:xu}}
\item
  Debugging-localisation experiment with injected rule errors, comparing
  rule-node localisation with graph-based retrieval over code as in
  RepoGraph and
  CodexGraph.\textsuperscript{\ref{fn:repograph}}\textsuperscript{\ref{fn:codex}}
\item
  Hyperbolic cold insertion and bug-localisation experiments against
  Euclidean controls.
\item
  A review study comparing graph/contract diffs with code diffs for
  readability.
\item
  CI/CD cost: run only tests tied to affected rules, against the full
  suite.
\item
  Reuse across projects and variants: produce a second setup (for
  example another scenario of the same rulebook, or a different
  company's project reusing shared modules) from the existing graph by a
  graph diff and measure tokens, defects and elapsed time against
  building it conventionally.
\item
  Generalisation to a non-game application with permissions and resource
  nodes, and to requirements-to-code traceability settings where link
  recovery between documents and code is itself the
  task.\textsuperscript{\ref{fn:r2code}}
\item
  A truly local model generating both the graph and source on the
  author's machine.
\item
  A user study of cross-department participation (people who do not read
  code correcting rules, viewing status and per-rule test results), and
  of access control and review for editable specifications.
\item
  Build graphs from several real, partly contradictory enterprise
  documents and measure drift between documents and code.
\item
  Encode naming and return-type conventions as graph nodes the checker
  can verify; resolve the remaining open rulings.
\end{enumerate}

\hypertarget{data-and-code-availability}{%
\section*{Data and Code Availability}\label{data-and-code-availability}}
\addcontentsline{toc}{section}{Data and Code Availability}

The experiment code, graph, contracts, rule tests, rulings and results
are in a public repository, under \texttt{verification/} (kept apart
from the original game source). Results reported here correspond to the
maintenance-experiment commit. The specification is the Game's publicly
available rulebook; we cite it by title and do not redistribute it, nor
any of the Game's artwork, text or trademarks. The file
\texttt{verification/rules.json} holds our own extraction of 374 rules
as the test index. The second test bed (graph builder, contract
generator, tests and results for the open rule set) is kept apart from
the Game files and carries the attribution given in Section 8. All model
calls used a hosted model through OpenRouter; no credentials are stored
in the repository. Runs are single, at temperature 0, and not bitwise
reproducible.

\hypertarget{references}{%
\section*{References}\label{references}}
\addcontentsline{toc}{section}{References}

\begin{enumerate}
\def\labelenumi{\arabic{enumi}.}
\tightlist
\item
  J.-R. Falleri, F. Morandat, X. Blanc, M. Martinez, M. Monperrus.
  ``Fine-grained and Accurate Source Code Differencing.'' ASE 2014,
  Västerås.
  \url{https://www.labri.fr/perso/falleri/img/slides/ase14.pdf} (slides;
  GumTree: \url{https://github.com/gumtreediff/gumtree})
\item
  X. Zhang, J. Lu, K. Liu, F. Xie. ``From Reading Code to Reading Spec:
  A Verified Layer for LLM-Driven Codebase Maintenance'' (PROOF).
  arXiv:2609.06383. \url{https://arxiv.org/pdf/2609.06383}
\item
  B. Meyer. ``Applying `Design by Contract'.'' \emph{IEEE Computer}
  25(10), 1992.
  \url{https://www.kth.se/social/files/59526bfb56be5b4f17000807/meyer-92-contracts.pdf}
\item
  F. Yamaguchi, N. Golde, D. Arp, K. Rieck. ``Modeling and Discovering
  Vulnerabilities with Code Property Graphs.'' IEEE Symposium on
  Security and Privacy, 2014.
  \url{https://mlsec.tu-berlin.de/docs/2014-ieeesp.pdf}
\item
  S. Ouyang, W. Yu, K. Ma, Z. Xiao, Z. Zhang, M. Jia, J. Han, H. Zhang,
  D. Yu. ``RepoGraph: Enhancing AI Software Engineering with
  Repository-level Code Graph.'' arXiv:2410.14684.
  \url{https://arxiv.org/abs/2410.14684}
\item
  X. Liu, B. Lan, Z. Hu, Y. Liu, Z. Zhang, F. Wang, M. Shieh, W. Zhou.
  ``CodexGraph: Bridging Large Language Models and Code Repositories via
  Code Graph Databases.'' arXiv:2408.03910 (first submitted 7 Aug 2024;
  listed as work in progress). \url{https://arxiv.org/abs/2408.03910}
\item
  S. Feng, B. Chen, B. H. Meyer, G. Mussbacher. ``LLM-Assisted
  Repository-Level Generation with Structured Spec-Driven Engineering.''
  FSE Companion '26 (34th ACM Joint European Software Engineering
  Conference and Symposium on the Foundations of Software Engineering),
  Montreal, July 5--9, 2026. DOI 10.1145/3803437.3805567. Preprint:
  \url{https://arxiv.org/pdf/2605.02455}
\item
  H. Grabowski (Hochschule Offenburg). ``The Spec Growth Engine:
  Spec-Anchored, Code-Coupled, Drift-Enforced Architecture for
  AI-Assisted Software Development.'' Preprint dated October 12, 2026.
  \url{https://arxiv.org/pdf/2606.27045}.
\item
  B. T. Gidey, T. Yang, N. Akbarpour, S. Bartucci, F. Calimeri, S. Wang.
  ``Better Specifications, Better Code: Fine-Tuning LLMs for Behavioral
  Contract Generation'' (CG²). \url{https://arxiv.org/pdf/2610.25616}
\item
  Á. G. Becker, G. B. de Oliveira, L. B. Rossato, A. R. Tavares.
  ``Boardwalk: Towards a Framework for Creating Board Games with LLMs.''
  arXiv:2508.16447. \url{https://arxiv.org/abs/2508.16447}
\item
  Y. Wang, J. Keung, X. Ma, Z. Mao, K. Chen, Y. Li. ``R2Code: A
  Self-Reflective LLM Framework for Requirements-to-Code Traceability.''
  \url{https://arxiv.org/pdf/2604.22432}
\item
  P. Xu. ``Does a Language Server Save Tokens for Coding Agents? A
  Measurement Methodology and Preliminary Study.'' June 2026.
  \url{https://arxiv.org/pdf/2608.13568}
\item
  J. Taylor (NeverHuman Research). ``No Accidental Software: Agent-First
  Canonical Code for Human-Code Entropy Reduction and
  30\(\times\)--500\(\times\) Lower Frontier-Model Requirements.''
  \url{https://arxiv.org/pdf/2606.14357}
\item
  M. Nickel, D. Kiela. ``Poincaré Embeddings for Learning Hierarchical
  Representations.'' NeurIPS 2017 (arXiv:1705.08039).
  \url{https://arxiv.org/abs/1705.08039}
\item
  I. Chami, A. Wolf, D.-C. Juan, F. Sala, S. Ravi, C. Ré.
  ``Low-Dimensional Hyperbolic Knowledge Graph Embeddings.'' ACL 2020,
  pp.~6901--6914. \url{https://aclanthology.org/2020.acl-main.617}
\item
  C. E. Jimenez, J. Yang, A. Wettig, S. Yao, K. Pei, O. Press, K.
  Narasimhan. ``SWE-bench: Can Language Models Resolve Real-World GitHub
  Issues?'' ICLR 2024. \url{https://arxiv.org/abs/2310.06770}
\item
  H. Yeung. ``KG-AST for Cheaper CI/CD: Budgeted Test Selection and AI
  Bug Review.'' arXiv:2611.06950 (dated 2026-10-15).
  \url{https://arxiv.org/abs/2611.06950}
\end{enumerate}

\end{document}